\documentclass[symmetry,review,submit,pdftex,oneauthor]{Definitions/mdpi} 

\firstpage{1} 
\pubvolume{1}
\issuenum{1}
\articlenumber{0}
\pubyear{2026}
\copyrightyear{2026}
\datereceived{ } 
\dateaccepted{ } 
\datepublished{ } 
\hreflink{https://doi.org/} 

\usepackage{bm}
\usepackage{amsthm}
\usepackage{slashed}
\usepackage{dblfloatfix}

\Title{Scalar Fields in Baryogenesis: A Role-Based Survey}

\TitleCitation{Scalar Fields in Baryogenesis: A Role-Based Survey}

\Author{Ufuk Aydemir \orcidA{}}

\AuthorNames{Ufuk Aydemir}

\isAPAStyle{%
       \AuthorCitation{U. Aydemir}
         }{%
        \isChicagoStyle{%
        \AuthorCitation{Lastname, Firstname}
        }{
        \AuthorCitation{Aydemir, U.}}}

\address[1]{\vspace{-0.6cm}\hspace{-4.6cm}Department of Physics, Middle East Technical University, Ankara 
06800, T\"urkiye; uaydemir@metu.edu.tr 
}

\abstract{
The baryon asymmetry of the Universe is not accounted for within the Standard Model (SM) of particle physics. A dynamical mechanism for generating this asymmetry, namely baryogenesis, therefore requires physics beyond the SM. In many baryogenesis mechanisms, scalar fields play important roles, notably in electroweak phase transitions, $CP$-asymmetric decays, and the generation or storage of charge asymmetries through coherent field dynamics. Scalar fields are also targets of collider searches and precision measurements, and can give rise to astrophysical and cosmological signatures in the context of baryogenesis. In this paper, we review the role of scalar fields in a broad range of baryogenesis mechanisms and discuss the relevant phenomenological constraints, as well as prospects for future experimental and observational tests.
}


\begin{document}
\tableofcontents
\vspace{0.2cm}
\section{Introduction}  \label{sec:intro}

There is no known reason for nature to have preferred matter over antimatter. However, on macroscopic scales, material consists overwhelmingly of baryons and electrons rather than their antiparticles. Since electric charge neutrality relates the net electron abundance to the net proton abundance, the matter--antimatter asymmetry can be characterized by the baryon asymmetry. This asymmetry is conventionally parametrized by the baryon-to-entropy ratio ($Y_B$), whose value is determined from cosmological observations as~\cite{Planck:2018vyg,ParticleDataGroup:2024cfk}
\begin{eqnarray}
  \label{eq:YB_def}
  Y_B \equiv \frac{n_B}{s} = (8.69\pm 0.06) \times 10^{-11},
\end{eqnarray}
where $n_B\equiv n_b-n_{\bar b}$, with $n_b$ ($n_{\bar b}$) denoting the
baryon (antibaryon) number density. The entropy density is
$s=\frac{2\pi^2}{45}g_{*s}T^3$, where $g_{*s}$ counts the effective
relativistic degrees of freedom contributing to the entropy. An
alternative parametrization is the baryon-to-photon ratio,
$\eta_B\equiv n_B/n_\gamma$, where $n_\gamma$ is the photon number
density. The current values of these parameters are related by $\eta_B\simeq7.04\,Y_B$.

The existence of the baryon asymmetry calls for an explanation. One possibility would be to treat it simply as an initial condition of the Universe, or of the postinflationary Universe if inflation occurred. However, this pre-existing asymmetry can be erased by baryon-number-violating processes of the SM, namely electroweak sphaleron transitions, unless protected by a conserved charge (i.e., $B-L$). Furthermore, treating such a small number as an unexplained initial condition would lead to a certain degree of fine-tuning, which is generally considered to be less satisfactory. These considerations motivate a dynamical origin of the asymmetry, an idea that goes back to the work of Sakharov~\cite{Sakharov:1967dj} and was discussed further by Kuzmin~\cite{KUZMIN}.
 
\subsection{Sakharov conditions and the Standard Model}
\label{subsec:sakharov}
For successful baryogenesis, three main conditions, called Sakharov's conditions~\cite{Sakharov:1967dj}, must 
be satisfied under the usual assumption of CPT invariance:\footnote{Some of these conditions can be relaxed in specific scenarios~\cite{Dolgov:1991fr}. A notable example is the idea of spontaneous baryogenesis, in which a homogeneous, time-dependent scalar background effectively breaks CPT for the plasma even though the underlying theory remains CPT invariant. We discuss this scenario in Section~\ref{subsec:spontaneous_baryogenesis}.}

\begin{enumerate}[label=(\roman*)]
 
\item baryon-number violation,
 \item C and CP violation,
 \item and departure from thermal equilibrium.
\end{enumerate}

The first condition is straightforward; we do need baryon-number-violating interactions to have a nonvanishing total baryon number. Condition (ii) is necessary to bias towards baryon-producing reactions against antibaryon-producing ones. And condition (iii) prevents detailed balance from erasing the generated asymmetry. For a more detailed discussion of each of these conditions, see Ref.~\cite{Riotto:1998bt}.

In the SM, baryon and lepton numbers are conserved at the classical level and in perturbative processes; the corresponding currents are anomalous~\cite{tHooft:1976rip} and both numbers change through nonperturbative effects. At zero temperature, these effects proceed through tunneling between electroweak vacua and are exponentially suppressed. At high temperatures (above the electroweak crossover), thermal transitions between these vacua proceed at an unsuppressed rate through sphaleron configurations~\cite{Klinkhamer:1984di,Kuzmin:1985mm}, violating $B+L$ while conserving $B-L$. The SM therefore satisfies Sakharov's first condition in the early Universe through anomalous electroweak baryon-number violation. 

The problems arise with the other two conditions. The $CP$ violation encoded in the complex phase of the CKM matrix is far too small to account for the observed baryon asymmetry~\cite{Shaposhnikov:1986jp,Shaposhnikov:1987tw,Gavela:1994ds,Gavela:1994dt}\footnote{Cold electroweak baryogenesis has been proposed as a scenario in which the strongly nonequilibrium dynamics of a rapid electroweak quench may enhance the effect of CKM $CP$ violation sufficiently to generate the observed asymmetry~\cite{Tranberg:2009de,Tranberg:2010af}. However, the required nonthermal electroweak transition relies on additional dynamics beyond the minimal SM.}. For the observed Higgs mass near $125\;\mathrm{GeV}$, the electroweak transition in the SM is a smooth
crossover~\cite{Kajantie:1996mn,Csikor:1998eu,DOnofrio:2015gop} and therefore does not provide the departure from thermal equilibrium required for electroweak baryogenesis. Consequently, successful baryogenesis requires physics beyond the SM. Many of the proposed baryogenesis  mechanisms rely on new scalar fields and thus will be discussed in this review.

\subsection{The role of scalars}
\label{subsec:why_scalars}

Scalar fields play important roles in proposed baryogenesis mechanisms. They can modify the thermal history and the nature of cosmological phase transitions, introduce new sources of $CP$ violation, take part in baryon- or lepton-number-violating interactions, or act as coherent time-dependent backgrounds that can generate particle asymmetries. We here briefly summarize these roles and leave the details to the corresponding sections.

\begin{itemize}

\item \textit{Order parameters for cosmological phase transitions.}
The scalar sector determines the vacuum structure of a theory and consequently the nature of its thermal phase transitions. In electroweak baryogenesis, additional scalar degrees of freedom can turn the electroweak crossover of the SM  into a first-order phase transition. Furthermore, in some cases, they give new sources of $CP$ violation associated with the varying scalar backgrounds across the expanding bubble walls (Section~\ref{sec:EWBG}).

\item \textit{Scalars in baryon- or lepton-number-violating decays.}
Heavy scalars can lead to asymmetries via out-of-equilibrium,
$CP$-violating decays into final states carrying different baryon or
lepton numbers. In decay baryogenesis, the baryon asymmetry is directly produced by baryon-number-violating decays. In leptogenesis, on the other hand, a lepton asymmetry is produced first,
either through the decays of scalar parent particles or through amplitudes in which scalars participate. Electroweak sphalerons partially convert this lepton asymmetry into a baryon asymmetry (Sections~\ref{sec:scalar_decay_baryogenesis}
and~\ref{sec:scalar_leptogenesis}).

\item \textit{Rolling backgrounds that produce effective biases.}
A time-dependent scalar background can couple derivatively to a baryon or lepton current. Such a background can bias particle and antiparticle populations, and hence, when baryon- or lepton-number-violating interactions are active, it can generate an asymmetry even in thermal equilibrium. This is the basic idea behind spontaneous baryogenesis (Section~\ref{subsec:spontaneous_baryogenesis}).

\item \textit{Charge-carrying condensates.}
Scalar fields can acquire large values along sufficiently flat directions of the potential. If these fields carry baryon or lepton number, the angular motion in field space can produce the corresponding asymmetry. This asymmetry is later transferred to ordinary particles through the decay of the condensate. This is the basic mechanism of Affleck--Dine baryogenesis (Section~\ref{subsec:affleck_dine}).

\item \textit{Axion- and ALP-driven dynamics.}
Axions and axion-like fields can take part in baryogenesis through several mechanisms. Most realizations discussed here utilize the coherent dynamics of the axion or ALP background. These realizations generally draw on ideas from spontaneous baryogenesis and the AD mechanism discussed above (Section~\ref{subsec:axion_baryogenesis}).
\end{itemize}

Taken together, these different roles indicate that scalar fields provide
a common link between otherwise distinct baryogenesis mechanisms,
connecting microscopic particle interactions with the dynamics of the
early Universe. Moreover, scalar sectors are central targets of future
collider and precision experiments and can leave observable cosmological
signatures~\cite{Barrow:2022gsu,Elor:2022hpa}. These theoretical connections and phenomenological prospects motivate a scalar-centered survey of baryogenesis.

\subsection{Scope and organization}
\label{subsec:scope}

This review surveys baryogenesis mechanisms in which scalar fields directly participate in the dynamics. We specifically focus on the physical role of the scalar sector in each scenario, rather than giving a comprehensive derivation of the formalism. We then discuss the conditions required for generating and preserving the asymmetry, together with the main particle-physics and cosmological constraints. We refer the reader to Refs.~\cite{Riotto:1998bt,Riotto:1999yt,Bodeker:2020ghk,DiBari:2021fhs}
for more detailed discussions of the general theory of baryogenesis.

The paper is organized as follows. Section~\ref{sec:EWBG} discusses
electroweak baryogenesis in extended scalar sectors, with emphasis on the
role of additional scalars in producing a first-order electroweak phase
transition and providing the required $CP$ violation.
Section~\ref{sec:scalar_decay_baryogenesis} considers baryogenesis from the
out-of-equilibrium decays of baryon-number-violating scalars, while
Section~\ref{sec:scalar_leptogenesis} discusses the different roles played
by scalars in leptogenesis. Section~\ref{sec:coherent_scalar_baryogenesis} considers 
baryogenesis from coherent scalar dynamics, including spontaneous baryogenesis,
Affleck--Dine baryogenesis, and axion- or ALP-driven mechanisms. 
Finally, Section~\ref{sec:outlook} compares the different mechanisms and
discusses future directions for testing them experimentally and
observationally.

\section{Electroweak Baryogenesis in Extended Scalar Sectors}
\label{sec:EWBG}
As emphasized in the Introduction, electroweak baryogenesis~\cite{Kuzmin:1985mm,Shaposhnikov:1986jp,Shaposhnikov:1987tw}
cannot be realized within the minimal SM with a standard thermal history, since the CKM phase provides insufficient $CP$ violation~\cite{Gavela:1994ds,Gavela:1994dt} and the electroweak transition at the observed Higgs mass is a smooth crossover~\cite{Kajantie:1996mn,Csikor:1998eu,DOnofrio:2015gop}.

For the required departure from thermal equilibrium, one typically seeks a strongly
first-order electroweak transition, leading to the formation and growth
of broken-phase bubbles. In the conventional charge-transport picture,
$CP$-violating interactions of plasma particles with the varying
scalar backgrounds across the bubble walls lead to particle asymmetries.
These asymmetries diffuse further into the symmetric phase, where they
bias electroweak sphaleron transitions to produce a baryon
asymmetry~\cite{Morrissey:2012db,vandeVis:2025efm}. 

A common way to go beyond the SM is to extend the scalar sector, which can help satisfy the requirements of $CP$ violation and departure from thermal equilibrium. The simplest scalar extensions to the SM generally introduce either a gauge singlet or a second Higgs doublet. A singlet can provide the scalar dynamics needed for a first-order transition, although by itself it does not supply the additional $CP$ violation required for successful electroweak baryogenesis. Such $CP$ violation can be introduced through higher-dimensional effective operators, which may arise from integrating out heavier degrees of freedom. On the other hand, if a second Higgs doublet is included instead, the model can accommodate both a first-order electroweak phase transition and additional $CP$ violation without higher-dimensional operators. We briefly discuss these two possibilities in turn and refer to reviews~\cite{Morrissey:2012db,vandeVis:2025efm} for more detailed treatments.

\subsection{Singlet-extended Standard Model (xSM)}
\label{subsec:xSM}

The simplest extension of the SM scalar sector introduces a real gauge-singlet field $S$. A representative zero-temperature potential in this case is given as
\begin{equation}
V(H,S)=
-\mu_H^2 H^\dagger H
+\lambda_H (H^\dagger H)^2
+\frac{1}{2}\mu_S^2 S^2
+\frac{1}{4}\lambda_S S^4
+\lambda_{HS} H^\dagger H S^2
+\cdots ,
\label{eq:xSM_potential}
\end{equation}
where $H$ is the SM Higgs doublet and $S$ is the singlet. The omitted terms depend on the symmetry imposed on the potential. In particular, odd powers of $S$ are absent when the potential is invariant under a $Z_2$ transformation, $S\rightarrow -S$. 

The phase-transition dynamics is based on the finite-temperature effective
potential,
\begin{equation}
V_{\rm eff}(H,S;T)
=
V+V_{\rm CW}+V_T+V_{\rm daisy},
\end{equation}
where $V$, $V_{\rm CW}$, $V_T$, and $V_{\rm daisy}$ respectively denote the tree-level potential in Eq.~\eqref{eq:xSM_potential}, the one-loop Coleman--Weinberg correction~\cite{Coleman:1973jx}, the finite-temperature corrections~\cite{Dolan:1973qd,Weinberg:1974hy}, and the daisy 
resummation of the bosonic zero modes~\cite{Arnold:1992rz}. As the tree-level structure is sufficient to illustrate the qualitative features relevant for this survey, we show only the scalar potential (given in Eq.~\eqref{eq:xSM_potential}), and refer to Ref.~\cite{Quiros:1999jp} for a
pedagogical treatment of the correction terms.

Real-singlet extensions have been studied extensively in connection with
electroweak baryogenesis~\cite{Ham:2004cf,Ahriche:2007jp,Profumo:2007wc,
Noble:2007kk,Barger:2007im,Espinosa:2011ax,Cline:2012hg,Cline:2013gha,
Fuyuto:2014yia,Profumo:2014opa,Kurup:2017dzf,Vaskonen:2016yiu,Bosse:2026bdk}. 
The additional singlet changes the finite-temperature effective potential and can create a barrier between the symmetric and broken minima. Depending on the parameters and symmetries of the new potential, the thermal evolution may proceed directly to the electroweak vacuum or may pass through an intermediate phase in which the singlet acquires a vacuum expectation value~\cite{Kurup:2017dzf}. 

The minimal real-singlet model does not include additional $CP$ violation. Therefore, studies generally focus only on the phase-transition dynamics and assume that the required $CP$ violation comes from some heavy degrees of freedom. These effects can be represented by higher-dimensional, effective operators at the electroweak scale. A frequently considered example in the $Z_2$-symmetric model modifies the top-quark Yukawa interaction according to
\begin{equation}
  \mathcal{L}_{\rm CPV}
  =
  -y_t\,\overline{Q}_L \widetilde H
  \left(
    1+c_t\frac{S^2}{\Lambda^2}
  \right)t_R
  +\mathrm{h.c.},
  \label{eq:xSM_CPV_operator}
\end{equation}
where $c_t$ is a complex coefficient and $\Lambda$ denotes the scale of the
ultraviolet physics~\cite{Cline:2012hg,Vaskonen:2016yiu}. The phase of the effective top-quark mass is spatially varying across the bubble wall due to the varying Higgs and singlet backgrounds. This provides a $CP$-violating contribution to the transport dynamics.

The scalar sector can instead be extended by a complex gauge
singlet~\cite{Espinosa:1993bs,Barger:2008jx,Cline:2009sn,Katz:2014bha,
Jiang:2015cwa,Chiang:2017nmu,Cheng:2018ajh,Grzadkowski:2018nbc,Roy:2025zvo}. Including a complex singlet changes both the vacuum structure and the range of possible thermal histories. Another advantage in this case is that one can also have a dark-matter candidate. As in the real-singlet case, however, the scalar potential alone does not provide the additional $CP$-violating source required for electroweak baryogenesis. Therefore, extra interactions are needed that communicate $CP$ violation to particles in the thermal plasma. In Ref.~\cite{Jiang:2015cwa}, for example, this effect is introduced through a dimension-six operator analogous to the effective interaction discussed above.

More elaborate singlet extensions include other ingredients for baryogenesis. Consider, for example, the singlet Majoron model, in which both a complex scalar singlet and right-handed neutrinos are added to the SM. The singlet spontaneously breaks lepton number and generates Majorana masses for these neutrinos. Ref.~\cite{Cline:2009sn} found that the singlet–Higgs coupling with sufficiently large Majorana Yukawa interactions can strengthen the electroweak transition. The study also noted that complex Yukawa couplings can provide the additional $CP$ violation.

\subsection{Two-Higgs-doublet models}
\label{subsec:2HDM}

The addition of a second scalar doublet was proposed to overcome the limitations of the SM already in the early work on electroweak baryogenesis~\cite{Shaposhnikov:1986jp,Shaposhnikov:1987tw}. This possibility was subsequently developed in explicit two-Higgs-doublet models (2HDMs)~\cite{Turok:1991uc,Land:1992sm,Hammerschmitt:1994fn,Huet:1995mm}. 2HDMs are particularly attractive in this context because the necessary modifications to the phase-transition dynamics and $CP$-violating sector of the SM can be achieved through renormalizable interactions, unlike in minimal singlet extensions.

A commonly studied 2HDM is based on a $Z_2$ symmetry acting as
$H_1\rightarrow -H_1$ (or an equivalent assignment), softly broken by the
$m_{12}^2$ term, with the scalar potential~\cite{Branco:2011iw,Inoue:2014nva}
\begin{align}
  V(H_1,H_2)
  ={}&
  m_{11}^2 H_1^\dagger H_1
  +m_{22}^2 H_2^\dagger H_2
  -\left[
    m_{12}^2 H_1^\dagger H_2+\mathrm{h.c.}
  \right]
  \nonumber\\
  &+\frac{\lambda_1}{2}(H_1^\dagger H_1)^2
  +\frac{\lambda_2}{2}(H_2^\dagger H_2)^2
  +\lambda_3(H_1^\dagger H_1)(H_2^\dagger H_2)
  +\lambda_4(H_1^\dagger H_2)(H_2^\dagger H_1)
  \nonumber\\
  &+\left[
    \frac{\lambda_5}{2}(H_1^\dagger H_2)^2
    +\mathrm{h.c.}
  \right].
  \label{eq:2HDM_potential}
\end{align}
When extended to the Yukawa sector, the $Z_2$ symmetry forbids tree-level
flavor-changing neutral currents, which the soft breaking in the scalar
potential does not reintroduce. Both doublets can acquire vacuum
expectation values,
\begin{equation}
  \langle H_i\rangle
  =
  \frac{1}{\sqrt{2}}
  \begin{pmatrix}
    0\\ v_i
  \end{pmatrix},
  \qquad
  v^2=v_1^2+v_2^2,
  \qquad
  \tan\beta=\frac{v_2}{v_1}.
\end{equation}
In a basis where the zero-temperature vacuum expectation values are real, physical $CP$ violation can arise from complex parameters in the scalar potential (or Yukawa sector). The potential in Eq.~(\ref{eq:2HDM_potential}) contains two possible complex parameters, $m_{12}^2$ and $\lambda_5$. Using the rephasing freedom and the minimization conditions leaves a single independent physical $CP$-violating phase, which may be expressed through the rephasing-invariant combination $\arg\!\left[(m_{12}^2)^2\lambda_5^*\right]$~\cite{Inoue:2014nva}. The relative phase between the finite-temperature expectation values varies across the bubble wall. This variation can induce a spatially dependent complex phase in the top-quark mass, providing a $CP$-violating source for top-quark transport~\cite{Fromme:2006cm}.

It was demonstrated that the required baryon asymmetry can be produced in restricted regions of the 2HDM parameter space~\cite{Fromme:2006cm,Cline:2011mm}. These studies, however, predate the more stringent electron-EDM limits~\cite{ACME:2018yjb,Roussy:2022cmp}. It was recently shown that the electron EDM predicted in regions relevant for electroweak baryogenesis typically exceeds the experimental bound by at least an order of magnitude~\cite{Biekotter:2025fjx}. This makes electroweak baryogenesis in the minimal $CP$-violating (complex) 2HDM in tension with EDM data, unless cancellations among different contributions or other suppression mechanisms reduce the electron EDM. Other constraints on the parameter space include flavor observables, electroweak precision measurements, and direct collider searches for additional scalars~\cite{Cline:2011mm,Biekotter:2025fjx}. 

Studies of the electroweak phase transition in both $CP$-conserving 2HDMs~\cite{Basler:2016obg,Dorsch:2017nza} and $CP$-violating 2HDMs~\cite{Basler:2017uxn} have found characteristic correlations between a strongly first-order transition and the non-SM scalar spectrum. These correlations include large mass splittings among the extra scalars as well as changes in the SM-like Higgs trilinear coupling. Gravitational-wave signatures from a first-order electroweak transition in 2HDMs were also investigated~\cite{Dorsch:2016nrg}.

The enlarged field space also permits multi-step electroweak phase transitions. This possibility was considered in Refs.~\cite{Land:1992sm,Hammerschmitt:1994fn}, where the Universe first enters an electroweak symmetry-broken phase and subsequently undergoes a first-order transition to the present vacuum. Such a scenario comes with its own requirements to achieve baryogenesis. For instance, if sphalerons are already strongly suppressed in the intermediate phase, the baryon asymmetry may not be efficiently produced during the second transition~\cite{Hammerschmitt:1994fn}.

More recent studies systematically explored multi-step thermal histories in several versions of the 2HDM~\cite{Blinov:2015sna,Bernon:2017jgv,Aoki:2021oez}. In particular, the first transition can be driven predominantly by one doublet, which acquires a nonzero vacuum expectation value, while that of the other remains close to zero. The Universe would then pass through this intermediate phase (with, for instance, $v_1\neq 0$ and $v_2\simeq 0$) before evolving to the present electroweak vacuum. In such scenarios, the baryon asymmetry can be produced during the first transition instead of the transition that establishes the present vacuum~\cite{Blinov:2015sna,Inoue:2015pza}. The viability of such a scenario depends on whether the sphaleron rates in these phases allow the produced asymmetry to survive~\cite{Inoue:2015pza}.

\subsection{Other electroweak baryogenesis models}  
\label{subsec:other}

Electroweak baryogenesis has also been investigated in other
extensions of the SM. Below, we briefly discuss supersymmetric
models, models with scalar fields in higher representations of
$SU(2)_L$, and composite Higgs models. These scenarios illustrate other ways extended scalar sectors lead to a first order phase transition, and in some cases, contain the necessary $CP$ violation. In many cases, the dynamics involve additional non-scalar degrees of freedom.

In the minimal supersymmetric Standard Model (MSSM), the Higgs sector resembles that of a Type~II 2HDM. A light scalar top (stop) can make the electroweak transition strongly first order through its contribution to the finite-temperature potential. $CP$ violation, meanwhile, can arise from complex phases in the chargino and neutralino sectors~\cite{Morrissey:2012db}. However, the conventional MSSM light-stop scenario is largely excluded by Higgs-rate measurements, particularly through the modification of gluon-fusion Higgs production induced by the light stop~\cite{Katz:2015uja,Liebler:2015ddv}. Viable regions of parameter space can still be found in extended frameworks such as the next-to-minimal supersymmetric Standard Model (NMSSM)~\cite{Cheung:2012pg,Bian:2017wfv}. We do not discuss supersymmetric electroweak baryogenesis in detail here since its dynamics generally involves scalar and fermionic superpartners beyond an extended Higgs sector alone. Nevertheless, we review Affleck--Dine baryogenesis in Section~\ref{subsec:affleck_dine}, since its central ingredient is the coherent dynamics of a charge-carrying scalar condensate, and analogous mechanisms can also be realized without supersymmetry.

Electroweak baryogenesis can also be realized in models containing scalar multiplets in higher-dimensional representations of $SU(2)_L$. A simple example is the real hypercharge-zero triplet extension of the SM. Similar to the 2HDM discussed above, this scalar sector can also yield a two-step thermal history, in which the (neutral component of the) triplet first acquires a vacuum expectation value before the Universe evolves to the present Higgs vacuum~\cite{Patel:2012pi}. The required $CP$ violation is not provided by this setup and must come from additional new physics. Lattice simulations find that this two-step sequence is realized only within a limited part of the parameter space~\cite{Niemi:2020hto}. Strongly first-order electroweak transitions 
have also been investigated in other examples such as inert triplet and quartet models~\cite{AbdusSalam:2013eya}, inert complex-triplet
models~\cite{Kazemi:2021bzj}, and the type-II seesaw scalar sector~\cite{Zhou:2022mlz}. There also exist general analyses that systematically examined larger electroweak multiplets~\cite{Ahriche:2014jna}, with a septuplet considered explicitly in Ref.~\cite{Wu:2023mjb}.

Among extensions involving higher electroweak multiplets, a well-studied
example is the Georgi--Machacek model~\cite{Georgi:1985nv}. The model augments the SM Higgs
doublet with one real and one complex scalar triplet. The scalar sector here can
be arranged to preserve custodial symmetry at tree level, and hence allows a nonzero
triplet vacuum expectation value without causing a large correction to the electroweak $\rho$ parameter. Strongly first-order transitions have been found for both direct and two-stage thermal histories in this scenario~\cite{Chiang:2014hia,Zhou:2018zli}. These studies focus on the phase-transition dynamics and sphaleron suppression, while they assume that the additional $CP$ violation required for successful electroweak baryogenesis is provided by other means.

Composite Higgs models provide a conceptually different picture. In
this case, the Higgs scalar appears as a pseudo-Nambu--Goldstone boson
(pNGB) of a strongly interacting new sector. In the minimal setup, the
low-energy field content is that of the SM, while the contributions of the
new sector to the effective Lagrangian appear through higher-dimensional
operators beginning at dimension six. For operators involving only the pNGB Higgs and its derivatives, the suppression scale is effectively the decay constant $f$, with
$\Lambda=g f$, where $g$ is the coupling of the strong sector and
$\Lambda$ its characteristic mass scale~\cite{Grinstein:2008qi}. It was
found in Ref.~\cite{Grinstein:2008qi} that to obtain both a strongly
first-order electroweak transition and sufficient additional $CP$ violation
one needs sizable dimension-six effects, corresponding to
$f\lesssim1$~TeV. Such a low value of $f$ faces strong constraints from precision Higgs measurements and direct searches for heavy resonances in composite Higgs models~\cite{Covone:2024elw,CMS:2026fjw,Jelodar:2026ihy,ATLAS:2022vkf}. By contrast, in nonminimal setups, additional pseudo-Nambu--Goldstone scalars can provide the ingredients needed for electroweak baryogenesis without relying mainly on these enhanced effective operators~\cite{Espinosa:2011eu,Chala:2016ykx}. There are also composite-Higgs models in which the strong sector directly participates in the electroweak transition~\cite{Bruggisser:2018mrt,Bruggisser:2018mus,Bruggisser:2022rdm}.

\subsection{Selected constraints}
\label{subsec:EWBG_constraints}

Electroweak baryogenesis is subject to three main constraints. First,
in addition to a sufficient departure from equilibrium, the sphaleron
transitions in the broken phase must be suppressed enough not
to erase the produced baryon asymmetry. The corresponding requirement
is conventionally stated as
\begin{equation}
\label{eq:PTcriterion}
 \frac{v_c}{T_c}\gtrsim 1,
\end{equation}
where $v_c\equiv v(T_c)$ denotes the electroweak order parameter at the
critical temperature $T_c$. This condition stands in for the underlying physical requirement on the washout rate induced by sphalerons in the broken phase; it must fall below the expansion rate quickly enough for the washout to remain small over the subsequent evolution. However, the perturbative implementation of this requirement is gauge dependent, and the corresponding bound is model dependent~\cite{Patel:2011th}.

Second, the additional sources of $CP$ violation required for electroweak baryogenesis face stringent low-energy constraints. The $CP$-violating interactions arising from the extended scalar sector can also induce electric dipole moments, making EDM searches among the most sensitive probes of these scenarios~\cite{ACME:2018yjb,Roussy:2022cmp,Inoue:2014nva}. In some realizations, however, partial cancellations among the various EDM contributions can leave viable regions of parameter space~\cite{Fuyuto:2019svr,Kanemura:2020ibp,Biekotter:2025fjx}. Alternative scenarios can also be constructed, where the couplings between the additional scalars and light fermions are suppressed, hence no such cancellation is needed~\cite{Aiko:2025tbk}.

Finally, the extended scalar sector is also constrained by direct searches for additional scalars, Higgs measurements, electroweak precision observables, and, depending on its flavor structure, flavor 
observables~\cite{Cline:2011mm,Inoue:2014nva,Basler:2017uxn}. 

\section{Baryogenesis from Baryon-Number-Violating Scalar Decays}
\label{sec:scalar_decay_baryogenesis}

A second broad class of baryogenesis mechanisms generates the asymmetry
through the out-of-equilibrium decays of heavy particles with
baryon-number- and $CP$-violating 
interactions~\cite{Toussaint:1978br,Weinberg:1979bt,Nanopoulos:1979gx,Barr:1979ye}.
Here, we focus on realizations in which the decaying parent particle is a
scalar. The three Sakharov conditions are satisfied differently from
electroweak baryogenesis:

\begin{itemize}

\item \textit{Baryon-number violation}: In decay baryogenesis, 
the interactions responsible for the heavy-scalar decays directly violate baryon number. 
If the asymmetry is generated before electroweak sphalerons freeze out, it must contain a
nonzero $B-L$ to survive sphaleron washout. In electroweak
baryogenesis, on the other hand, baryon-number violation is provided by the
sphaleron transitions themselves.

\item $CP$ \textit{violation}: The required $CP$ violation comes from the
asymmetry between $CP$-conjugate partial decay rates, typically produced
through the interference of tree-level and loop-level amplitudes. This is different from the electroweak baryogenesis scenario, where the $CP$-violating source is associated with spatially varying complex fermion masses across the bubble wall.

\item \textit{Departure from equilibrium}: The asymmetry is efficiently produced once the interactions (decays, inverse decays, and relevant scattering processes) cannot maintain the abundance of the parent particle at its equilibrium value. The situation is different in electroweak baryogenesis, where the departure from equilibrium occurs due to the bubble walls propagating through the thermal plasma during a first-order phase transition.

\end{itemize}

Decay-baryogenesis mechanisms were developed mostly in the context of grand unified theories~\cite{Ignatiev:1978uf,Yoshimura:1978ex,Yoshimura:1979gy}, which naturally contain heavy particles with baryon-number-violating interactions. Grand unification is not, however, required, and similar dynamics can arise in any framework containing heavy states with such decays. After introducing the general mechanism below, we discuss models involving colored scalars.

\subsection{General mechanism}
\label{subsec:scalar_decay_general}

The basic idea of decay baryogenesis is as follows~\cite{KolbTurner}. A heavy
species $X$ is present in the thermal bath and has
baryon-number-violating decay channels with $CP$-asymmetric rates. As the Universe expands, it cools, and the reactions that maintain chemical equilibrium become inefficient. The out-of-equilibrium decays of $X$ and $\bar X$ then produce a net baryon asymmetry. Here, we briefly review the basic ingredients of the mechanism.

Let $X$ denote such a heavy scalar.\footnote{The discussion here assumes different 
parent states $X$ and $\bar X$. However, there are cases that do not follow this structure. 
For instance, in the scenario known as post-sphaleron baryogenesis, a 
self-conjugate real scalar can decay into six quarks or six antiquarks
through colored diquark mediators after electroweak sphalerons have
decoupled (Section~\ref{subsec:colored_scalars_decay_baryogenesis}).} As
a representative example, consider
\begin{equation}
\label{decays}
 X\to qq,
 \qquad
 X\to \bar q\ell ,
\end{equation}
together with the corresponding $CP$-conjugate decays of $\bar X$, where $q$ and $\ell$ denote a quark and a lepton, respectively. The final states in Eq.~(\ref{decays}) have different baryon numbers, making baryon-number violation manifest.

As we pointed out previously, baryon-number-violating decays alone are not
sufficient to generate an asymmetry; $CP$ violation is also required.
Otherwise, the baryon asymmetry produced by $X$ decays would be 
cancelled by the antibaryon asymmetry produced by $\bar X$ decays. Assuming equal initial abundances of $X$ and $\bar X$, the net baryon
asymmetry produced per $X$--$\bar X$ pair is given by
\begin{equation}
 \epsilon_X
 =
 \frac{1}{\Gamma_X}
 \sum_a B_{f_a}
 \left[
 \Gamma(X\to f_a)-\Gamma(\bar X\to \bar f_a)
 \right],
 \label{eq:epsilon_X_decay_baryogenesis}
\end{equation}
where $a$ labels the decay channels, $B_{f_a}$ is the baryon number
carried by the final state $f_a$, and $\Gamma_X$ denotes the common total
decay width of $X$ and $\bar X$. If the scalar is self-conjugate, the same expression is valid with $\bar X$ replaced by $X$, but the asymmetry is then defined per scalar decay, not per $X$--$\bar X$ pair.

The third Sakharov condition, departure from equilibrium, can arise from cosmological expansion. It is not enough that the equilibrium abundance of $X$ is Boltzmann suppressed when $T<m_X$. What matters is whether the reactions that produce and deplete $X$ can maintain chemical equilibrium as the Universe expands~\cite{Toussaint:1978br,Weinberg:1979bt}.

At temperatures $T\gg m_X$, production and depletion reactions, if sufficiently rapid, keep the number density $n_X$ close to its equilibrium value $n_{X,\mathrm{eq}}$. As the temperature falls below $m_X$, the equilibrium abundance becomes Boltzmann suppressed. The actual abundance can continue to track this decrease if the depletion reactions are still sufficiently rapid with respect to the Hubble expansion. When these reactions can no longer maintain chemical equilibrium, $n_X$ departs from $n_{X,\mathrm{eq}}$. However, this departure still does not guarantee a required amount of asymmetry since inverse decays and other washout processes can remain active enough to suppress its accumulation.

For decays and inverse decays, this competition with the Hubble expansion can
be characterized by the decay parameter
\begin{equation}
 K_X\equiv\frac{\Gamma_X}{H(T=m_X)}.
\end{equation}
The regime $K_X\lesssim1$ corresponds approximately to weak washout, in which decays and inverse decays are already inefficient around $T\sim m_X$. For $K_X\gtrsim1$, on the other hand, inverse decays can initially maintain the abundance close to equilibrium and wash out an early baryon asymmetry, corresponding to the strong-washout regime. This does not, however, preclude successful baryogenesis since a surviving asymmetry is still possible if the inverse processes become inefficient later~\cite{DiBari:2021fhs}. The amount of final asymmetry depends on the full kinetic evolution of the parent abundance and the relevant washout processes.

This characterization in terms of $K_X$ assumes that decays and inverse
decays are the dominant processes controlling the abundance of $X$.
Annihilations and other scattering processes may also maintain chemical
equilibrium. Annihilations are self-quenching, since their rate per particle
decreases as the abundance of $X$ is depleted~\cite{KolbTurner,Riotto:1998bt}.
One should note that this alone does not ensure that their
effect on the abundance is negligible. Their
overall impact is model dependent and must be taken into account if their
rates are significant around the time of asymmetry production.

The baryon asymmetry yield is estimated as
\begin{equation}
 Y_B\equiv\frac{n_B}{s}
 \sim
 \epsilon_X\,\kappa\,Y_X ,
 \label{eq:decay_baryogenesis_yield}
\end{equation}
where
$n_B=n_b-n_{\bar b}$, $ Y_X\equiv n_X/s=n_{\bar X}/s$ is the abundance of either parent species before decay. The efficiency factor 
$\kappa$ 
accounts for inverse decays,
baryon-number-violating washout processes, possible entropy production, and
other effects that reduce the surviving asymmetry.

\subsection{Colored scalars in decay baryogenesis}
\label{subsec:colored_scalars_decay_baryogenesis}

Heavy scalars involved in baryon-number-violating decay mechanisms often
arise as colored fields, either as the decaying particles or as mediators.
The simultaneous presence of leptoquark and diquark couplings for the same
scalar necessarily violates baryon number since the two couplings require
incompatible baryon-number assignments~\cite{Ma:1998hn,Dorsner:2016wpm,Assad:2017iib}.
Baryon-number violation can also arise in sectors containing only diquark
scalars through additional interactions in the scalar potential~\cite{Baldes:2011mh}. 
In such a case, one can have a color-singlet scalar that undergoes baryon-number-violating multibody decays through the colored mediators, as realized in post-sphaleron
baryogenesis~\cite{Babu:2006xc,Babu:2008rq,Babu:2013yca,Patra:2014goa}.\footnote{Another mechanism involving scalars is $B$-mesogenesis~\cite{Elor:2018twp,Alonso-Alvarez:2021qfd}, in which a long-lived scalar produces $B$ mesons through its decays and a heavy colored scalar can mediate their exotic decays. The baryon asymmetry arises from $CP$-violating $B$-meson oscillations and subsequent decays into ordinary hadrons and dark-sector particles. See also Ref.~\cite{Davoudiasl:2026qba} for a more recent realization.}

Such colored fields can be introduced directly as extensions of the SM.
However, grand unified theories provide a more fundamental motivation, since
these fields arise naturally as components of scalar multiplets in these theories~\cite{Dorsner:2012nq,Aydemir:2015oob}. The conventional
decay-baryogenesis mechanism in minimal $SU(5)$~\cite{Georgi:1974sy} does
not survive electroweak sphaleron
washout~\cite{Kuzmin:1985mm,Ma:1998hn,Fukugita:2002hu}, since
$B-L$ is conserved in this framework. Therefore, initial conditions with vanishing
$B-L$ yield a pure $B+L$ asymmetry, which is erased once sphaleron
transitions come into thermal equilibrium.

This conclusion does not apply to all $SU(5)$-based scenarios. For example,
delayed decays of colored Higgs scalars can first generate equal baryon and
lepton asymmetries, which will lead to $B-L=0$. Additional lepton-number-violating
interactions can then erase the lepton asymmetry before sphalerons become
effective, leaving a $B-L$ asymmetry that survives
sphaleron processes ~\cite{Fukugita:2002hu}.\footnote{This is not a
leptogenesis mechanism. The asymmetry in this case is generated by the decays of
colored Higgs scalars, while the lepton-number-violating interactions only
reprocess the resulting lepton component.}

By contrast, $SO(10)$~\cite{Fritzsch:1974nn} contains $B-L$ as a gauge
symmetry, which can be spontaneously broken at high energies along different
symmetry-breaking chains~\cite{Chang:1983fu,Chang:1984uy,Aydemir:2019ynb}. The breaking of this symmetry allows decays of suitable heavy scalars to produce $B-L$ asymmetry. This asymmetry is then partially converted into the final baryon asymmetry by sphalerons.

One concrete realization in the $SO(10)$ framework is provided by the out-of-equilibrium decays of heavy color-sextet scalars~\cite{Patel:2022nek}. A different possibility is to employ the
reprocessing of an initially $B-L$-conserving GUT asymmetry by lepton-number-violating interactions, in analogy with the $SU(5)$ case above~\cite{Gu:2007bw}. There are also models with $B-L$-violating GUT-scale scalar decays connected to dimension-seven nucleon-decay operators, including those arising from leptoquark interactions~\cite{Babu:2012iv,Babu:2012vb,Hati:2018cqp}.

\subsection{Selected constraints}
\label{subsec:scalar_decay_constraints}

The same interactions responsible for generating the baryon
asymmetry can also erase it. Inverse decays and other baryon-number-violating reactions 
tend to restore chemical equilibrium and reduce the asymmetry. Therefore, the condition $\Gamma_X\lesssim H(T=m_X)$ alone is not enough to ensure successful baryogenesis. The washout reactions must also become inefficient before they erase too much asymmetry. These effects are included in the model-dependent efficiency factor $\kappa$ appearing in Eq.~\eqref{eq:decay_baryogenesis_yield}.

The outcome also depends on whether electroweak sphalerons are in equilibrium during asymmetry production. In the standard radiation-dominated early thermal history, electroweak sphaleron transitions enter equilibrium when the temperature falls below
$\sim 10^{12}\,\mathrm{GeV}$~\cite{Nardi:2005hs} and remain effective until they
freeze out near the electroweak crossover. A lattice calculation gives the
freeze-out temperature as~\cite{DOnofrio:2014rug}
\begin{equation}
 T_{\rm sph}=(131.7\pm2.3)\,\mathrm{GeV}.
\end{equation}

If an asymmetry is generated at temperatures $T_{\rm sph}<T\lesssim 10^{12}\,\mathrm{GeV}$, its evolution depends on its $B-L$ content. Since sphalerons violate $B+L$ and conserve $B-L$, they can erase a pre-existing baryon asymmetry with $B-L=0$. On the other hand, a nonzero $B-L$ asymmetry gets redistributed between baryon and lepton number. If there are additional interactions that violate $B-L$, they are required to become inefficient before they wash out this charge. If the asymmetry is produced above the sphaleron equilibration scale ($\sim 10^{12}\,\mathrm{GeV}$), it is not immediately processed  and its $B+L$ component may still be erased when sphalerons come into equilibrium. If the decays occur below $T_{\rm sph}$, as in post-sphaleron baryogenesis, electroweak sphalerons no longer affect the generated baryon asymmetry. Meanwhile, washout effects through baryon-number-violating interactions of the new sector may remain relevant. Therefore, as noted before, successful decay baryogenesis requires not only that the parent particles decay out of equilibrium, but also that the produced asymmetry survives the washout reactions that remain in equilibrium.

Another important constraint comes from nucleon stability. In particular, if a colored scalar possesses both leptoquark and diquark couplings, its exchange can generate $\Delta B=1$ operators that induce proton decay. In such a case, one can avoid the proton-decay limits~\cite{Super-Kamiokande:2020wjk,Super-Kamiokande:2026yep} by taking the relevant scalars to be sufficiently heavy.  Another possibility is to suppress the relevant couplings. Such suppression can arise from additional symmetries, flavor structure, or the geometric structure of the underlying theory. For instance, in conventional Pati--Salam models, where gauge coupling unification at a single scale is not imposed, the commonly adopted scalar sector possesses a discrete symmetry that protects proton stability~\cite{Mohapatra:1980qe}. In one of the noncommutative-geometry realizations of Pati--Salam unification, with gauge coupling unification at a single scale, a scalar whose gauge quantum numbers would allow both leptoquark and diquark couplings does not cause proton decay because the underlying geometry forbids the latter couplings~\cite{Aydemir:2018cbb}. Another class of interactions relevant to nucleon stability arises in scenarios containing only diquark scalars. These interactions can generate $\Delta B=2$ processes such as neutron--antineutron oscillations, as in post-sphaleron baryogenesis (Section~\ref{subsec:colored_scalars_decay_baryogenesis}). These scenarios are constrained by searches for neutron--antineutron oscillations and flavor-changing neutral-current (FCNC) observables~\cite{Babu:2008rq,Babu:2013yca,Baldo-Ceolin:1994hzw,Super-Kamiokande:2020bov}. See Refs.~\cite{Fridell:2021gag,Mohapatra:2022ler} for recent studies in this context.

The complex couplings responsible for the decay asymmetry can also contribute to low-energy $CP$-violating observables. In scalar-diquark realizations, for example, they can induce a neutron electric dipole moment~\cite{Fridell:2021gag}. Yet, the size of this contribution depends on the flavor and chiral structures of the model. In the right-handed, flavor-symmetric setup of Ref.~\cite{Fridell:2021gag}, it is suppressed by chirality and loop effects. Therefore, the phases relevant for baryogenesis may not suffer from neutron-EDM constraints in such models.
\section{Scalars in Decay Leptogenesis}
\label{sec:scalar_leptogenesis}

Another broad class of mechanisms employs leptogenesis~\cite{Fukugita:1986hr}
to generate the baryon asymmetry. In this framework, an asymmetry is first
produced in the lepton sector with a nonzero $B-L$ component. As discussed in Section~\ref{subsec:scalar_decay_constraints}, electroweak
sphaleron transitions are in equilibrium over the range
$132\;\mathrm{GeV}\lesssim T\lesssim 10^{12}\;\mathrm{GeV}$
~\cite{Nardi:2005hs,DOnofrio:2014rug}. In this regime, they partially
convert the lepton asymmetry into baryon asymmetry.

The dynamics generating the initial lepton asymmetry closely parallels
the decay-baryogenesis mechanism discussed in the previous section. A
$CP$-asymmetric, out-of-equilibrium process produces the asymmetry,
whereas inverse decays and other lepton-number-violating reactions tend
to wash it out. The Sakharov conditions are therefore satisfied in much
the same way as in decay baryogenesis. The main difference is
that the asymmetry in this case is first stored in the lepton sector and is
then reprocessed by electroweak sphalerons.

The original proposal of leptogenesis relied on the out-of-equilibrium decays of heavy
right-handed Majorana neutrinos~\cite{Fukugita:1986hr} and is naturally
realized within the type-I seesaw mechanism. Since the decaying particles are
fermions in this minimal realization, it is not directly within the main scope of
the present review. Nevertheless, it provides the standard framework against
which scalar realizations of leptogenesis can be compared. Such
realizations utilize, for example, right-handed sneutrinos, lepton-number-violating scalar
triplets, and scalar leptoquarks, as we will discuss later in this section.

Decay-based leptogenesis mechanisms can be broadly classified as thermal
or nonthermal. In thermal leptogenesis, the heavy parent states are
produced through interactions with the thermal plasma, and their out-of-equilibrium decays generate the lepton asymmetry. In the nonthermal case, on the other hand, the relevant states are produced through inflaton decays or other nonequilibrium processes. 


The discussion of the general mechanism below focuses primarily on thermal
realizations. We summarize only the basic framework needed for the present
discussion and refer to Refs.~\cite{Davidson:2008bu,Fong:2012buy,Bodeker:2020ghk}
for more detailed treatments.

\subsection{General mechanism}
\label{subsec:scalar_leptogenesis_general}

The leptogenesis mechanism is originally realized through the decays of thermally-produced
heavy right-handed Majorana neutrinos~\cite{Fukugita:1986hr},
\begin{equation}
 N_i\to L_\alpha H,
 \qquad
 N_i\to \overline{L}_\alpha H^\dagger ,
\end{equation}
where $i$ labels the neutrino generation, $L_\alpha$ is a lepton doublet
of flavor $\alpha$, and $H$ is the Higgs doublet. Notice that since $N_i$ is a Majorana fermion, both final states in this equation are accessible, and the two decays differ in lepton number by two units. Although this realization involves fermionic parent particles, the same basic mechanism
applies when the decaying states are scalars.

Consider a heavy complex scalar  $S$  with decay channels
\begin{equation}
S\to f_a,
\qquad
S^\dagger\to \bar f_a ,
\end{equation}
where the $f_a$ denote multiparticle final states and $\bar f_a$ their
$CP$ conjugates. If the final states carry different lepton numbers, the lepton-number symmetry is violated. Assuming equal initial abundances of $S$ and $S^\dagger$, the lepton asymmetry generated per $S$--$S^\dagger$ pair
is given by
\begin{equation}
\label{leptonasymmetry}
\epsilon_{\scriptscriptstyle S}
=
\frac{1}{\Gamma_S}
\sum_a L_{f_a}
\left[
\Gamma(S\to f_a)
-
\Gamma(S^\dagger\to\bar f_a)
\right],
\end{equation}
where $L_{f_a}$ is the lepton number of the final state $f_a$ and
$\Gamma_S$ denotes the common total decay width of $S$ and $S^\dagger$.
For a self-conjugate scalar, the asymmetry is defined per scalar decay rather than per $S$--$S^\dagger$ pair, as pointed out above for decay baryogenesis.

The $CP$ violation required for a nonzero decay asymmetry arises from the
interference of a tree-level decay amplitude with a loop amplitude
containing a $CP$-even absorptive phase arising from on-shell intermediate
states~\cite{Kolb:1979qa,Nir:2005js}. A single scalar with only one set of
interactions may not be sufficient to produce the required asymmetry. This is the case, for instance, in minimal scalar-triplet leptogenesis~\cite{Ma:1998dx,Hambye:2005tk,AristizabalSierra:2014nzr}, as
we will discuss in the next subsection.

As in the decay-baryogenesis mechanism discussed above, the competition between decays, inverse decays, and 
the cosmological expansion can be characterized by
\begin{equation}
 K_S\equiv\frac{\Gamma_S}{H(T=m_S)}.
\end{equation}
$K_S\lesssim1$ and $K_S\gtrsim1$ correspond to weak and strong
washout regimes, respectively. Successful leptogenesis is possible in both regimes, with the surviving asymmetry determined by the 
kinetic evolution of the parent abundance and the relevant washout 
processes~\cite{Davidson:2008bu,Fong:2012buy,Bodeker:2020ghk}. The asymmetry yields are given by
\begin{equation}
 Y_L\sim \epsilon_{\scriptscriptstyle S}\,\kappa\,Y_S,
 \qquad
 Y_{B-L}\simeq -Y_L,
 \qquad
 Y_B=c_{\rm sph}Y_{B-L},
 \label{eq:scalar_leptogenesis_yield}
\end{equation}
where $Y_S\equiv n_S/s=n_{S^\dagger}/s$ denotes the abundance of $S$ (or equivalently $S^\dagger$) before decay, $\kappa$ accounts for production and washout effects, and $c_{\rm sph}$ is the sphaleron conversion factor, with $c_{\rm sph}=28/79$ for the SM particle content~\cite{Harvey:1990qw}.

Scalar parents carrying gauge charges can have additional features absent
for gauge-singlet parents, such as right-handed neutrinos. In the case of
electroweak scalar triplets, for instance, gauge interactions can keep the
parent particles close to thermal equilibrium even when the
lepton-number-violating decay interactions are
weak~\cite{Hambye:2005tk,AristizabalSierra:2014nzr}. These interactions do not
directly erase $B-L$, but they can reduce the departure from equilibrium
and hence suppress the asymmetry generation.

\subsection{Common models and recent developments}
\label{subsec:scalar_leptogenesis_models}

Since this is a scalar-based survey, we focus here on leptogenesis
scenarios in which scalar fields participate directly in generating the
lepton asymmetry. Therefore, we do not consider conventional leptogenesis driven
only by the decays of heavy Majorana neutrinos.

In supersymmetric models, the right-handed neutrinos are accompanied by
their scalar partners, the right-handed sneutrinos. Their decays can generate
a lepton asymmetry through soft supersymmetry-breaking terms, a mechanism
known as soft leptogenesis~\cite{Grossman:2003jv,DAmbrosio:2003nfv}. In this case, the relevant soft terms lead to mixing between sneutrino and antisneutrino states and provide $CP$ violation. This mixing also lifts the degeneracy between the two real sneutrino mass eigenstates. When the mass splitting is comparable to the sneutrino decay width, the contribution to the decay asymmetry can be resonantly enhanced. Then, a sizable lepton asymmetry can be produced even with a single generation of right-handed neutrinos. The last feature separates soft leptogenesis from conventional resonant leptogenesis (discussed below), which involves nearly degenerate
right-handed neutrinos from different generations. More generally, soft
leptogenesis can receive contributions from direct $CP$ violation in
sneutrino decays, in addition to the mixing-induced contribution, as well as
from the interference between mixing and decay~\cite{Grossman:2004dz}.

A nonsupersymmetric realization is provided by scalar-triplet leptogenesis in the Type-II seesaw mechanism~\cite{Ma:1998dx,Hambye:2005tk,AristizabalSierra:2014nzr}. In the convention $Q=T_3+Y$, the model contains a complex electroweak triplet $\Delta\sim(\mathbf{1},\mathbf{3},+1)$, while the Higgs and lepton
doublets have hypercharges $Y_H=+1/2$ and $Y_L=-1/2$, respectively. The
triplet couples to pairs of lepton doublets and to pairs of Higgs
doublets. Then, its decay channels are
\begin{equation}
 \Delta\rightarrow \overline{L}\,\overline{L},
 \qquad
 \Delta\rightarrow HH ,
\end{equation}
together with the corresponding $CP$-conjugate decays of $\Delta^\dagger$.
Notice that the existence of both of these interactions implies lepton-number violation. Since the triplet here is assumed to be much heavier than the electroweak scale, it can be integrated out, which gives rise to the Weinberg operator. This operator violates lepton number and generates Majorana masses for the light neutrinos after electroweak symmetry breaking. However, as noted in Section~\ref{subsec:scalar_leptogenesis_general}, a triplet with no other source of lepton-number violation cannot produce a decay asymmetry at one loop. Therefore, early models use two triplets so that interference between the tree-level amplitude and the one-loop self-energy contribution involving the second triplet produces the required $CP$ violation~\cite{Ma:1998dx}. Supersymmetric
versions of this framework were studied in Refs.~\cite{Hambye:2000ui,DAmbrosio:2004rko}. It was shown in the latter work that soft supersymmetry-breaking terms can lead to resonant leptogenesis with only one vectorlike pair of triplets.

Alternatively, heavy right-handed neutrinos can be introduced in addition
to the scalar triplet. This is the case seen in the hybrid Type-I+II seesaw mechanism. In this scenario, one has additional physical phases and heavy states that can generate a nonvanishing
decay asymmetry. Depending on the mass hierarchy, the asymmetry can arise
from triplet decays with loops that contain virtual right-handed neutrinos,
or from right-handed-neutrino decays involving the triplet~\cite{Hambye:2003ka,AristizabalSierra:2014nzr}. Several analyses focused on the
latter possibility, where the triplet modifies the $CP$ asymmetry produced
in the decays of the lightest right-handed neutrino or sneutrino~\cite{Rodejohann:2004cg,Gu:2004xx,Antusch:2004xy,Gu:2006wj}. These are relevant to our discussion because the scalar triplet plays a dynamical role even though the decaying parent is not always a scalar.

Another common leptogenesis scenario is realized in Majoron models, where a
complex singlet scalar is added to the SM field content. Similar to some
forms of the hybrid scenarios discussed above, the lepton asymmetry here is
generated through right-handed-neutrino decays, while the scalar
participates in the dynamics. For instance, Ref.~\cite{Vilja:1993uw} showed that one can get a
sufficiently large asymmetry from out-of-equilibrium decays of right-handed neutrinos provided that singlet-mediated annihilations remain too weak to thermalize the right-handed neutrinos. In a Majoron dark-matter model, Ref.~\cite{King:2024idj} accounted for the observed baryon asymmetry through resonant leptogenesis~\cite{Pilaftsis:1997jf,Pilaftsis:2003gt}. In this scenario, higher-dimensional operators that explicitly break lepton number generate a small mass splitting between the initially degenerate right-handed neutrinos. This splitting allows a resonant enhancement of the decay asymmetry.

Decay leptogenesis can also be realized with scalar leptoquarks. Ref.~\cite{Fridell:2024otl} considered a model containing the scalar leptoquarks $S_1$, $S_3$, and $\widetilde R_2$. Lepton-number-violating trilinear scalar interactions contribute to the radiative generation of
Majorana neutrino masses and open the $\Delta L=2$ decay channel $S_1\rightarrow H\widetilde R_2^{\dagger}$, provided that it is kinematically allowed. Out-of-equilibrium $S_1$ decays in this channel then lead to lepton asymmetry. Meanwhile, the interference with loop amplitudes involving $S_3$ provides the required $CP$ violation. However, the trilinear and Yukawa couplings of $S_1$ mediate $\Delta L=2$ scattering processes that can wash out the generated asymmetry. In Ref.~\cite{Fridell:2024otl}, the relevant washout processes were taken into account to determine viable regions of parameter space consistent with experimental constraints. 

Another example of a decay leptogenesis mechanism is ALP leptogenesis~\cite{Cataldi:2024bcs}. In this scenario, the ALP is a nonthermal source of right-handed Majorana neutrinos via its out-of-equilibrium decays. The $CP$-asymmetric neutrino decays then produce lepton asymmetry. This mechanism requires a relatively heavy ALP and therefore cannot be realized with the regular QCD axion.


\subsection{Selected constraints}
\label{subsec:scalar_leptogenesis_constraints}

As in other decay-based baryogenesis mechanisms, leptogenesis can also suffer
from washout effects. Inverse decays and lepton-number-violating scatterings
tend to restore chemical equilibrium, which, as a result, can erase the generated $B-L$
asymmetry. The asymmetry can survive only if these processes become sufficiently inefficient
early enough in the subsequent thermal evolution~\cite{Davidson:2008bu,Bodeker:2020ghk}.

If the scalar parents carry gauge charges, there is another effect that must be taken into account. As we discussed in Section~\ref{subsec:scalar_leptogenesis_general}, gauge-mediated annihilations can keep the parent abundance close to thermal equilibrium and deplete it before a sufficient number of out-of-equilibrium decays occur. This effect is important for electroweak
scalar triplets~\cite{Hambye:2005tk,AristizabalSierra:2014nzr} and can also
arise for scalar leptoquarks~\cite{Fridell:2024otl}, the latter of which also participate in strong
interactions. The determining factor here is then the competition between the decay rate and the gauge-annihilation rate.

The neutrino sector can lead to additional constraints, depending on how neutrino masses are generated. For instance, the upper bounds on the light-neutrino masses commonly derived in
hierarchical type-I leptogenesis do not always apply to type-II or
hybrid scenarios. This is because the scalar-triplet contribution weakens the
relation between the decay asymmetry and the light-neutrino mass matrix
~\cite{Hambye:2003ka,Antusch:2004xy}. Nevertheless, useful information can still be obtained from neutrino-oscillation data, cosmological limits on the sum of neutrino masses, and searches for neutrinoless double beta decay~\cite{Esteban:2024eli,DESI:2024mwx,KamLAND-Zen:2024eml}. These observations can constrain the corresponding Yukawa couplings, scalar vacuum expectation values, and Majorana phases~\cite{Mandal:2022zmy}. 

The scalar leptogenesis can also be probed by direct and indirect searches for the corresponding scalar particles. Electroweak triplets are constrained by searches for singly and doubly
charged scalars as well as by charged-lepton-flavor-violating processes~\cite{ATLAS:2021jol,Mandal:2022zmy}. Similarly, leptoquark realizations face the corresponding collider and flavor constraints~\cite{Fridell:2024otl,ATLAS:2024huc}. More generally, the observation of lepton-number violation at accessible energies could strongly
constrain a leptogenesis scenario if the same interactions would have induced
efficient washout in the early Universe~\cite{Deppisch:2014hva}. 

\section{Baryogenesis from Coherent Scalar Dynamics}
\label{sec:coherent_scalar_baryogenesis}

\subsection{Spontaneous baryogenesis}
\label{subsec:spontaneous_baryogenesis}

The spontaneous baryogenesis mechanism employs a scalar field $\theta$ derivatively coupled to the baryon current~\cite{Cohen:1987vi,Cohen:1988kt}. A particularly distinctive feature of this mechanism is that the second and third Sakharov conditions do not have to be satisfied in the conventional manner. Baryon-number-violating interactions in this case can produce a net asymmetry even in thermal equilibrium. This is because the time-dependent scalar background leads to an environment that effectively violates CPT symmetry. Furthermore, microscopic $C$ and $CP$ violation is not necessary since the sign of $\dot{\theta}$ already determines the direction of the bias. This mechanism was improved in later studies that treated the scalar dynamics, including the backreaction effects, explicitly~\cite{Dolgov:1994zq,Dolgov:1996qq}. Below, we first discuss the original idea and then turn to these improvements.

The field $\theta$ may be identified with a pseudo-Nambu--Goldstone boson
arising from the spontaneous breaking of an approximate global $U(1)$
symmetry. For a complex scalar field $\Phi$ responsible for this breaking,
the vacuum can be parametrized as
$
 \langle\Phi\rangle
 =
 f/\sqrt{2},
$
where $f$ denotes the symmetry-breaking scale. The field can be expanded around its vacuum expectation value as
\begin{equation}
 \Phi(x)
 =
 \frac{1}{\sqrt{2}}\left(f+\rho(x)\right)
 e^{i\theta(x)},
\end{equation}
where $\rho$ is the radial mode and $\theta\equiv\phi(x)/f$ is the
dimensionless angular degree of freedom associated with the spontaneously
broken symmetry. The radial mode here is taken to be heavy and it is integrated out.
Notice that a small explicit violation of the associated shift symmetry is encoded in a
potential $V(\theta)$, which gives the pNGB a nonzero mass and drives its
cosmological evolution.

The Lagrangian density relevant at energies below the mass of the radial mode is given by
\begin{equation}
\label{SponLag}
 \mathcal{L}
 \supset
 \frac{1}{2}f^2\partial_\mu\theta\,\partial^\mu\theta
 +J_B^\mu\partial_\mu\theta
 -V(\theta),
\end{equation}
where the coefficient of the derivative interaction is normalized to
unity. In terms of the canonically normalized field $\phi$, the
derivative interaction is suppressed by the symmetry-breaking scale $f$. The field $\theta$ therefore couples
derivatively to the baryon current\footnote{Although we write the interaction in terms of the baryon current for definiteness, an analogous derivative coupling to a lepton-number current can also realize spontaneous leptogenesis~\cite{Yamaguchi:2002vw,Ibe:2015nfa}.}, which is assumed to be nonconserved due to baryon-number-violating interactions in the underlying
theory~\cite{Cohen:1988kt}. 

A commonly chosen potential for Eq.~(\ref{SponLag}) is
\begin{equation}
 V(\theta)
 =
 \Lambda^4
 \left[
 1-\cos\left(\theta\right)
 \right],
 \label{eq:spontaneous_baryogenesis_potential}
\end{equation}
where $\Lambda\ll f$ characterizes the explicit symmetry-breaking scale.
Near its minimum, the potential is approximately quadratic, with
$m_\theta^2=\Lambda^4/f^2$. In an expanding Universe, the field initially
displaced from the minimum stays nearly frozen for
$H\gg m_\theta$ (with Hubble friction arising from the $\sqrt{|g|}=a^3$ factor in the action for spatially flat FLRW metric). When the Hubble parameter $H$ is comparable to the mass parameter, the field begins to roll, activating the time-dependent bias from the derivative interaction.

For a spatially homogeneous, time-dependent background, $\theta=\theta(t)$, the
derivative term selects a preferred timelike direction. This is important since this background effectively breaks CPT for the plasma, although the interaction in Eq.~(\ref{SponLag}) is Lorentz invariant and the underlying theory is CPT invariant. The interaction term is then given by
\begin{equation}
 \mathcal L_{\rm int}
 =
 \dot\theta J_B^0
 =
 \dot\theta n_B .
\end{equation}
Since this expression has the same form as a chemical potential, the original construction interpreted the rolling background as an effective baryonic chemical potential\footnote{The literal
interpretation of $\dot\theta$ as a chemical potential has been questioned in the literature.
In particular, the relation between $\dot\theta$ and a baryonic chemical
potential can depend on the field representation~\cite{Arbuzova:2016qfh}.
Although the derivative interaction need not produce the
baryon--antibaryon energy splitting ordinarily associated with a chemical
potential, a kinetic treatment can still yield a baryon asymmetry
proportional to $\dot\theta$ without relying on this
interpretation~\cite{Dasgupta:2018eha}\label{footnote-chem-pot}.},
$\mu_B^{\rm eff}\simeq \dot\theta$. The equilibrium distributions of particles and antiparticles involve chemical potentials of opposite signs. Therefore, depending on the sign of $\dot\theta$, the rolling motion biases the plasma toward a baryon or antibaryon excess. In the original treatment, the baryon-number production rate associated with the decay of the oscillating field was estimated as
$|\dot n_B|\simeq \Gamma f^2|\dot\theta|$, where $\Gamma$ is the decay rate
of the $\theta$ field~\cite{Cohen:1988kt,Dolgov:1996qq}. Integrating over the
relaxation of the field gives $|\Delta n_B|\simeq \Gamma f^2|\Delta\theta|$, thus the integrated asymmetry scales linearly with the initial  misalignment, $|\Delta n_B|\propto |\theta_{\rm in}|$. However, as we will discuss below (see Eq.~\ref{cubicrate}), this linear dependence does not hold in the dynamical particle-production treatment.

A more dynamical treatment was developed in
Refs.~\cite{Dolgov:1994zq,Dolgov:1996qq}, where fermion production by the
time-dependent pNGB background $\theta(t)$ was calculated explicitly. The
backreaction of the produced fermions then leads to an equation of motion
for $\theta$ that is nonlocal in time. In this case, asymmetry is the result of particle production by an evolving classical background. This is in contrast with the chemical equilibrium description above and the corresponding caveats noted in footnote~\ref{footnote-chem-pot}.

The problem is most tractable in the small-misalignment regime
$|\theta|\ll1$, where the potential in
Eq.~(\ref{eq:spontaneous_baryogenesis_potential}) can be approximated as
$V(\theta)\simeq m_\theta^2f^2\theta^2/2$. The particle-production calculation of
Ref.~\cite{Dolgov:1996qq} gives an asymmetry
\begin{equation}
\label{cubicrate}
 n_B\propto\theta_{\rm in}^{\,3},
\end{equation}
rather than the linear scaling that the simple chemical-potential treatment above implies.

The small-misalignment approximation is useful to simplify the field evolution, but it does not
capture the dynamics close to the top of the potential. Recently, Ref.~\cite{Krasnov:2025fbo} investigated the case with arbitrary misalignment angles. At large angles, a direct analysis is
complicated due to the intrinsically nonlocal fermionic backreaction. The study
argues that the relevant adiabaticity conditions are parametrically satisfied in this framework,
which allows the backreaction to be described by a local Markovian term while
preserving the nonlinear dependence on $\theta$ in the pNGB potential.\footnote{A heuristic treatment of the nonlocal backreaction in an earlier version of Ref.~\cite{Krasnov:2025fbo} was criticized in Ref.~\cite{Cline-published}. The treatment summarized here instead relies on the Markovian/adiabatic approximation used in the revised version.} By using this treatment, the study finds that the cubic scaling breaks down at large misalignment angles. Understanding the dynamics for large angles is important since there are corresponding cosmological implications. Primordial fluctuations of the phase can cause different regions to cross the top of the potential, leading to the formation of closed domain walls~\cite{Khlopov:1998nm,Rubin:2000dq} whose subsequent collapse can source a stochastic gravitational-wave background~\cite{Hiramatsu:2010yz}.

The dependence on the initial conditions leads to an additional
cosmological requirement. If the initial phase varies randomly between
different regions of the Universe, regions with opposite misalignments can
generate asymmetries of opposite signs, leading to cancellations on large
scales. In an inflationary realization, this problem can be avoided if the
$U(1)$ symmetry is already broken before, or sufficiently early during,
inflation and is not restored afterwards.

For the cosine potential in Eq.~\eqref{eq:spontaneous_baryogenesis_potential}, the pNGB field $\theta$ can alternatively play the role of the inflaton, as in the scenario called natural
inflation~\cite{Freese:1990rb}. As in any inflationary scenario, a pre-existing asymmetry or one generated during inflation (except near the very end) would be strongly diluted. Therefore, the relevant asymmetry must be generated during reheating through the inflaton dynamics~\cite{Dolgov:1996qq}. It was recently argued that the minimal models with a cosine potential, with the standard post-inflationary evolution, are difficult to reconcile with cosmological data~\cite{Stein:2021uge}. The tension is due to the predicted values of the tensor-to-scalar ratio $r$ and scalar spectral index $n_s$ being jointly disfavored by the Planck constraints~\cite{Planck:2018jri,Stein:2021uge}. However, models that involve nonminimal couplings, additional gauge interactions, or warm-inflation dynamics can still be viable~\cite{DosSantos:2023iba,Alam:2024fid,Montefalcone:2022jfw}.

Alternatively, $\theta$ can be a spectator field during inflation, contributing a subdominant fraction of the energy density, as in the scenario considered in Ref.~\cite{Krasnov:2025fbo}. The $U(1)$ symmetry is assumed to be spontaneously broken before or during inflation, with the symmetry-breaking scale satisfying $f\gtrsim H_\ast$, where $H_\ast$ is the inflationary Hubble parameter. This condition keeps the inflationary fluctuations of the angular field, $\delta\theta\sim H_\ast/(2\pi f)$, relatively small. Meanwhile, the condition $m_\theta\ll H_\ast$ ensures that the angular mode stays light and nearly frozen during inflation. As the Hubble rate decreases after inflation, the field begins to roll at some point and can produce the baryon asymmetry.

Inflationary fluctuations of the angular field can also make the resulting baryon asymmetry spatially inhomogeneous, potentially producing regions with an antibaryon excess within an otherwise baryon-dominated Universe~\cite{Khlopov:2000as,Dolgov:2000xp}. If these regions are large enough to survive annihilation, they may evolve into antimatter objects,
which can leave signatures in cosmic-ray antihelium and diffuse gamma-ray emission~\cite{Belotsky:1998kz,Golubkov:2000xz,Weiss:2026}.

The spontaneous baryogenesis mechanism has been applied to various scenarios. In spontaneous cogenesis, for example, the same scalar is responsible for both the baryon asymmetry and dark matter~\cite{March-Russell:2011ang,Kamada:2012ht}. Nonminimal gravitational couplings were also investigated as modifications to the main mechanism~\cite{Dubbini:2025jjz}. Further cosmological applications and developments can be found in Refs.~\cite{Barenboim_2019,Simone_2017,DeSimone:2016ofp}.

\subsection{Affleck--Dine baryogenesis}
\label{subsec:affleck_dine}

Affleck--Dine (AD) baryogenesis~\cite{Affleck:1984fy,Dine:1995kz} shares some similarities with spontaneous baryogenesis, the main one being that both rely on the coherent evolution of scalar fields. However, the origin of the asymmetry is different in the two cases. In spontaneous baryogenesis, the motion of the scalar phase biases baryon-number-violating processes via a derivative coupling to the baryon (or lepton) current. In the AD mechanism, on the other hand, the asymmetry is stored directly in the motion of a charged complex scalar condensate. We restrict ourselves here to the general AD mechanism and briefly comment on supersymmetric and nonsupersymmetric realizations.

To illustrate the basic mechanism, consider a complex scalar field $X$ carrying a global charge $q_X$, which may correspond to baryon or lepton number~\cite{Affleck:1984fy,Barrie:2021mwi}. Assuming that the field is homogeneous,  we can write $X(t)=(\rho(t)/\sqrt{2})e^{i\alpha(t)}$, where $\rho(t)$ is the radial amplitude and $\alpha(t)$ is its phase. The Lagrangian (per unit comoving volume) in the FLRW background is then
\begin{equation}
 L=a^3\left[\frac12\dot\rho^2+\frac12\rho^2\dot\alpha^2-V(\rho,\alpha)\right],
\end{equation}
where $a(t)$ is the scale factor in the flat FLRW metric. The charge density stored in the condensate is
\begin{equation}
 n_{q_X}=j^0_{q_X}
 =
 2q_X\,{\rm Im}\!\left(X^\ast\dot X\right)
 =
 q_X\rho^2\dot\alpha ,
 \label{eq:AD_charge_density}
\end{equation}
where the current density is $j^\mu_{q_X}=-iq_X\left(X^*\partial^\mu X-X\partial^\mu X^*\right)$. Therefore, a nonzero asymmetry corresponds to a rotation, $\dot\alpha\neq0$, in the complex field plane. Such a rotation can be sourced when $\partial V/\partial\alpha\neq0$, which follows from the equation of motion for the phase,
\begin{equation}
 \label{eq:eom_AD}
\frac{1}{a^3}\frac{d}{dt}
\left(a^3\rho^2\dot\alpha\right)
=
-\frac{\partial V}{\partial\alpha}.
\end{equation}
With the expression in Eq.~(\ref{eq:AD_charge_density}), Eq.~(\ref{eq:eom_AD}) takes the more familiar form $\dot n_{q_X}+3Hn_{q_X}=-q_X(\partial V/\partial\alpha)$,
where $H$ is the Hubble parameter. In the Affleck--Dine mechanism, the $U(1)_X$ symmetry is explicitly broken by terms in the potential $V$, making $V$ dependent on the phase $\alpha$. The angular gradient acts as a torque in field space and sources the momentum conjugate to the phase, $a^3\rho^2\dot\alpha$. This quantity can be considered as the comoving angular momentum of the condensate in field space. Consequently, this rotation yields a nonzero charge density through Eq.~(\ref{eq:AD_charge_density}).

As part of the mechanism, the field is initially displaced far from the origin (i.e., large $\rho$). As the Hubble rate decreases and the field begins to evolve toward its low-energy minimum, the torque drives the rotation of the condensate and generates a nonzero charge density, as pointed out above. Once the charge-violating terms become negligible, charge within a comoving volume is approximately conserved. Decay or evaporation of the condensate later transfers the stored asymmetry to the particle plasma. If $q_X$ corresponds to baryon number, the transferred charge directly generates a baryon asymmetry. This asymmetry is subject to sphaleron reprocessing, as discussed in Section~\ref{subsec:scalar_decay_constraints}. Similarly, if the field carries lepton number or $B-L$, sphaleron processes partially convert the corresponding asymmetry into baryon asymmetry.

To recap, the general AD mechanism requires three main ingredients for the generation and preservation of the asymmetry: an initially displaced field with a large radial amplitude $\rho$, an angular gradient $\partial V/\partial\alpha$ that sources the charge, and approximate conservation of the charge once a sufficient asymmetry is generated. Realizations of this mechanism differ mainly in how they provide the initial displacement and the phase-dependent terms.

The other Sakharov conditions are realized through the condensate dynamics, as well. The required $CP$ violation can arise from relative complex phases in the terms that generate the angular potential or from the initial phase of the condensate~\cite{Dine:1995kz}. Departure from thermal equilibrium is inherent in the condensate dynamics since, as a coherent field configuration, the condensate is not a thermal state. The asymmetry here is generated as a result of the evolution of the classical field configuration, rather than as a result of thermal scattering processes. In other words, the generation of the asymmetry in this mechanism is intrinsically nonthermal.

The canonical realization of the AD mechanism appears in supersymmetric models. Combinations of squark and slepton fields can parametrize $D$- and $F$-flat directions at the renormalizable level~\cite{Gherghetta:1995dv} carrying baryon or lepton number. The field $X$, introduced above, represents an effective (complex) coordinate describing the collective motion of the scalar fields along the corresponding flat direction. Supersymmetry-breaking terms generated during inflation (i.e., Hubble-induced terms) can drive the field to a large value along this direction, while nonrenormalizable interactions stabilize it. This gives the first of the ingredients, emphasized above, for generating the asymmetry. The second ingredient, the phase dependence of the potential, is provided by $A$-terms. As the Hubble rate decreases, the low-energy soft $A$-terms become important relative to their Hubble-induced counterparts. If these symmetry-breaking contributions favor different angular minima, the instantaneous minimum can shift as the relative magnitudes of these contributions change. The competition between them can displace the condensate from the minimum, yielding $\partial V/\partial\alpha\neq0$. Even if Hubble-induced $A$-terms are absent or suppressed, the low-energy $A$-terms can generate angular motion if the condensate phase is initially misaligned with their angular minimum~\cite{Kasuya:2008xp,Kamada:2008sv}. This motion generates the corresponding asymmetry if the flat direction carries baryon or lepton number. For a review on AD baryogenesis in supersymmetric theories, we refer to Ref.~\cite{Allahverdi:2012ju}.

Supersymmetry is not, however, necessary for AD baryogenesis, as is clear from our discussion of the general mechanism above. For instance, the AD field can be a charged pseudo-Nambu--Goldstone boson whose approximate symmetry keeps the radial potential sufficiently flat. Additional explicit breaking of the baryon or lepton symmetry yields the phase dependent terms that drive angular motion~\cite{Harigaya:2019emn}.

A different mechanism for driving the angular motion was proposed in so-called ratchet baryogenesis, or pendulum leptogenesis, where the oscillating inflaton couples resonantly to a complex scalar carrying baryon or lepton number~\cite{Bamba:2016vjs,Bamba:2018bwl}. Because of the forced-pendulum-like dynamics at reheating, the phase acquires the required rotation that produces the corresponding asymmetry. A realization of this mechanism was constructed also with Higgs inflation. In this case, the additional scalar responsible for baryogenesis also helps stabilize the vacuum up to the Planck scale and leads to light neutrino masses~\cite{Barrie:2020hiu}.

Another nonsupersymmetric version of the AD mechanism is realized in the type-II seesaw framework~\cite{Barrie:2021mwi,Barrie:2022cub}. In this case, the scalar triplet responsible for Majorana neutrino masses carries lepton number and participates in the inflationary dynamics. Lepton-number-violating terms in the potential drive the angular motion of the condensate, and hence yield a lepton asymmetry. This asymmetry is reprocessed later into a baryon asymmetry by electroweak sphalerons.

\subsection{Axion- and ALP-driven baryogenesis}
\label{subsec:axion_baryogenesis}

Axions and axion-like particles (ALPs) can also effectively serve as background fields for baryogenesis~\cite{Marsh:2015xka}. They are pNGBs of spontaneously broken approximate global $U(1)$ symmetries, with small explicit symmetry breaking terms. Thus, they possess approximate shift symmetries at low energies. These symmetries lead to a shallow potential whose size is controlled by the explicit symmetry-breaking; a small explicit breaking leads to a small mass parameter. When the Hubble rate is much larger than the effective mass ($H\gg m_a$), the field is overdamped by Hubble friction and can remain displaced from its minimum. Once the Hubble rate becomes comparable to the mass ($H\sim m_a$), the field begins to roll toward the minimum. If the field interacts with the plasma weakly enough, it stays out of thermal equilibrium and continues its classical evolution. Furthermore, the underlying shift symmetry allows derivative couplings to particle currents.

Up to this point, the setup closely follows that of spontaneous baryogenesis. The same idea can therefore be implemented by using axions and ALPs with the appropriate interactions. Depending on the structure of the explicit symmetry breaking, one can also employ here an AD-like mechanism where the asymmetry is stored in a rotating condensate and transferred to the plasma later. In addition to these, we will discuss in this subsection realizations that rely on the nonthermal production of heavy states or the generation of helical gauge fields.

Let us start with models that follow the spontaneous-baryogenesis route. Axions and ALP frameworks naturally possess the main ingredients for this mechanism: a coherently evolving background with derivative couplings to particle currents. For a homogeneous rolling background, the bias is commonly characterized, up to normalization conventions, by
\begin{equation}
\mu_{\rm eff}\sim\frac{\dot a}{f_a},
\end{equation}
where $a$ denotes the axion or ALP field and $f_a$ is its decay constant. Furthermore, their anomalous couplings to gauge fields provide possibilities beyond the basic picture. A rolling axion or ALP can generate a charge asymmetry for a broad class of couplings to the Standard Model, even when it does not couple directly to the baryon- or lepton-number-violating interaction~\cite{Domcke:2020kcp}. The interpretation of $\dot a/f_a$ as a chemical potential may, however, be subject to the same caveats pointed out in footnote~\ref{footnote-chem-pot} of Section~\ref{subsec:spontaneous_baryogenesis}.

An early ALP-driven realization generates the baryon asymmetry through leptogenesis, using the postinflationary evolution of an axion-like field with an anomalous coupling to the electroweak gauge sector~\cite{Kusenko:2014uta}. The rolling background induces the effective charge bias, with the corresponding instantaneous equilibrium lepton asymmetry scaling as $n_L^{\rm eq}\propto\mu_{\rm eff}T^2$. In this model, sufficiently rapid $\Delta L=2$ processes mediated by heavy Majorana neutrinos drive the plasma toward this biased equilibrium~\cite{Kusenko:2014uta}. A lepton asymmetry can survive once these reactions become inefficient while the rolling background is still active. Note that this is different from thermal leptogenesis, in which on-shell heavy Majorana neutrinos are produced and their out-of-equilibrium, CP-asymmetric decays generate the lepton asymmetry. In this case, instead, the Majorana neutrinos appear as virtual intermediate states in lepton-number-violating scattering processes. Therefore, the setup is more related to the original heuristic, equilibrium-based spontaneous-baryogenesis, presented in Section~\ref{subsec:spontaneous_baryogenesis} than to the more systematic particle-production treatment, also discussed there.

In a second class of mechanisms, a global charge is stored in the rotation of a scalar condensate, as in the AD mechanism. In a scenario called axiogenesis~\cite{Co:2019wyp}, an early source of PQ-symmetry breaking imparts angular motion to the PQ field, and once the radial mode has settled to its minimum, the charge density takes the form
\begin{equation}
 n_{\rm PQ}=f_a^2\dot\theta .
\end{equation}
Strong sphalerons communicate the PQ rotation to quark chiral charges, while electroweak sphalerons convert part of this chiral asymmetry into baryon number. The resulting quasi-equilibrium baryon density has the form $n_B=c_B\dot\theta T^2$, with the same parametric dependence as in the heuristic spontaneous-baryogenesis picture. In this case, however, the PQ charge remains stored in the rotating condensate and does not relax away~\cite{Co:2019wyp}. Some constructions use the phase dynamics of supersymmetric flat directions to realize spontaneous-baryogenesis-like mechanisms instead of directly transferring the charge stored in the condensate~\cite{Chiba:2003vp,Takahashi:2003db}.

The stored-charge picture has other cosmological implications. In minimal
axiogenesis, the rotational energy is eventually converted into axion dark
matter, which can lead to its overproduction. This can be avoided 
with a heavy QCD axion~\cite{Co:2022aav}, which decays before matter-radiation 
equality and thus no longer serves as dark matter, while still solving the strong
$CP$ problem. Recently, a QCD-axion cogenesis scenario has been considered in a type-I seesaw construction, in which an early kinetic misalignment connects the generation of the baryon asymmetry with the axion dark-matter abundance~\cite{Chun:2026jgn}. 

Axion rotation can produce an asymmetry also through lepton-number-violating interactions, as in the mechanism known as lepto-axiogenesis~\cite{Co:2020jtv}. The construction assumes the presence of the dimension-five Weinberg operator responsible for Majorana neutrino masses. The lepton-number-violating interactions generated by this operator convert the charge asymmetries produced by the rotating background into a lepton asymmetry. The lepton asymmetry is then partially converted into a baryon asymmetry by electroweak sphalerons.

Another scenario was considered in Ref.~\cite{Domcke:2019mnd}, in which an axion-like field drives inflation. In this case, a Chern--Simons interaction with the SM gauge sector amplifies helical gauge fields and chiral fermionic asymmetries during inflation. This provides the initial conditions for the subsequent evolution of the thermal plasma, in which the anomalous relation between gauge-field helicity and $B+L$ allows the decay of the helicity to generate a baryon asymmetry. In other words, the asymmetry arises from gauge dynamics, not from the background bias generated by derivative couplings discussed in Section~\ref{subsec:spontaneous_baryogenesis}.\footnote{There is also a scenario known as ALP leptogenesis~\cite{Cataldi:2024bcs}, which utilizes the nonthermal production of right-handed Majorana neutrinos from ALP decays (and thus it is included in the decay leptogenesis discussion in Section~\ref{subsec:scalar_leptogenesis_models}).}

\subsection{Selected constraints}
\label{subsec:coherent_constraints}

As with the mechanisms discussed in the previous sections, the baryon asymmetry generated through coherent scalar dynamics also faces the risk of washout by residual baryon- or lepton-number-violating processes. Moreover, another constraint can arise from inflationary fluctuations of the scalar field, particularly when the scalar is light during inflation. These fluctuations can be transferred to the baryon density and generate relatively large baryon isocurvature perturbations. The corresponding observational bounds can constrain the inflationary scale, the parameters of the scalar dynamics, and the thermal history after inflation~\cite{DeSimone:2016ofp,Kasuya:2008xp}.

There are additional constraints on Affleck--Dine (AD) scenarios due to the evolution of charged condensates. Instabilities can occur during this evolution, causing spatial perturbations to grow and eventually leading to fragmentation. The fragments can form objects known as $Q$-balls if the potential supports the corresponding nontopological soliton solutions~\cite{Coleman:1985ki,Kusenko:1997ad,Heeck:2020bau}. $Q$-ball formation is particularly natural for sufficiently flat potentials~\cite{Kusenko:1997vi,Kasuya:1999wu}, and can thus arise readily in supersymmetric models. If the $Q$-balls carry baryon or lepton charge~\cite{Kusenko:1997zq}, they can transfer the corresponding asymmetry to the thermal plasma. However, for successful baryogenesis, this process should not cause excessive entropy production or other late-time effects that would dilute the produced baryon asymmetry. Moreover, $Q$-balls can affect the relic abundance, and can themselves compose dark matter if they are stable enough. In that case, their abundance is constrained by the dark matter density~\cite{Kusenko:1997si,Kusenko:1998yi,Fujii:2002kr}. Stable $Q$-balls also face other astrophysical constraints~\cite{Kusenko:2005du,Cotner:2016dhw}.

Axion and ALP baryogenesis models are subject to constraints similar to those discussed above. If the field remains long-lived, its coherent oscillations can contribute appreciably to the relic energy density and can even account for the entire dark matter~\cite{Arias:2012az,Adams:2022pbo}. Such a dark matter scenario faces cosmological and astrophysical constraints, together with the corresponding isocurvature bounds on axion and ALP dark matter~\cite{Bae:2018mlv,Feix:2019lpo}. If the scalar instead becomes an appreciable component of the cosmic energy density before decaying, the resulting entropy production can dilute a previously generated asymmetry~\cite{DeSimone:2016ofp}.

\section{Outlook}
\label{sec:outlook}

\subsection{Comparison of the scalar roles}
\label{subsec:comparison_roles}

The mechanisms discussed in this survey cover the main roles scalar fields play in baryogenesis. In electroweak baryogenesis (Section~\ref{sec:EWBG}), scalar backgrounds play the role of order parameters in a first-order phase transition, and their variation across the expanding bubble walls provides the $CP$-violating sources driving particle transport. By contrast, in both scalar decay baryogenesis (Section~\ref{sec:scalar_decay_baryogenesis}) and scalar decay leptogenesis (Section~\ref{sec:scalar_leptogenesis}), the scalars appear as particle excitations, either as the decaying parent states or through loop amplitudes that give rise to the decay asymmetry. In spontaneous baryogenesis (Section~\ref{subsec:spontaneous_baryogenesis}) and the Affleck--Dine mechanism (Section~\ref{subsec:affleck_dine}), the scalar appears instead as a coherent background. Its evolution either creates a bias for charge-violating processes in the plasma or stores the asymmetry in the condensate. Axion and ALP realizations (Section~\ref{subsec:axion_baryogenesis}) also fit into this picture. These realizations follow a route similar to the coherent mechanisms above or involve anomalous gauge couplings that generate the asymmetry. Related scenarios based on the nonthermal production of heavy particles are discussed with decay leptogenesis in Section~\ref{sec:scalar_leptogenesis}. The various roles of scalars in baryogenesis mechanisms are summarized in Table~\ref{tab:comparison}.

These mechanisms also differ in how they satisfy the Sakharov conditions of departure from thermal equilibrium and $CP$ violation. In electroweak baryogenesis, the departure from thermal equilibrium is provided by a first-order phase transition, while in decay mechanisms it is provided by out-of-equilibrium decays. Spontaneous baryogenesis is different since a time-dependent background allows asymmetry generation even while the relevant charge-violating interactions are in thermal equilibrium. In Affleck--Dine baryogenesis, the asymmetry is produced by the out-of-equilibrium evolution of a charged condensate. As for $CP$ violation, decay mechanisms rely on complex phases in the couplings. In electroweak baryogenesis, complex phases in the underlying interactions can give rise to position-dependent $CP$-violating sources as the scalar backgrounds vary across the bubble walls. In some coherent-background scenarios, $CP$ violation is instead associated with the initial configuration of the scalar field. Axion and ALP realizations cover some of these possibilities, depending on how the asymmetry is generated.

These different roles are associated with various experimental and observational constraints, as discussed in Sections~\ref{subsec:EWBG_constraints}, \ref{subsec:scalar_decay_constraints}, \ref{subsec:scalar_leptogenesis_constraints}, and \ref{subsec:coherent_constraints}. Electroweak baryogenesis is connected to the scalar sector and can be probed through electric dipole moments and collider searches. A first-order phase transition can also contribute to the stochastic gravitational-wave background. Decay baryogenesis can be associated with $\Delta B=2$ processes, whereas decay leptogenesis can connect the baryon asymmetry with neutrino-mass generation and can be probed indirectly through neutrino properties and $\Delta L=2$ processes. Coherent-background scenarios are directly tied to the cosmological history and can connect baryogenesis with inflation, dark matter, and in some axion models, with the strong CP problem. In certain cases, coherent dynamics and nonstandard cosmological expansion leave imprints in the primordial gravitational-wave spectrum.
\\

\begin{table}[H]
\caption{Comparison of the scalar roles in baryogenesis. The entries are only descriptive. Additional details, including the thermal or nonthermal nature
of each mechanism, are given in the relevant sections.\label{tab:comparison}}
\small
\newcolumntype{C}{>{\centering\arraybackslash}X}
\newcolumntype{L}{>{\raggedright\arraybackslash}p{2.6cm}}
\begin{adjustwidth}{-\extralength}{0cm}
\begin{tabularx}{\fulllength}{LCCCCC}
\toprule
\textbf{Mechanism} & \textbf{Scalar Role} & \textbf{\boldmath$B/L$ Violation}
& \textbf{\boldmath$CP$ Source} & \textbf{Departure from Equilibrium}
& \textbf{Main Constraints}\\
\midrule
Electroweak baryogenesis\newline (Section~\ref{sec:EWBG})
& order parameter
& sphalerons
& position-dependent wall sources
& first-order transition
& EDMs, Higgs and collider data\\
\midrule
Decay baryogenesis\newline
(Section~\ref{sec:scalar_decay_baryogenesis})
& decaying parent
& direct $B$; requires $B-L\neq0$ above $T_{\rm sph}$
& tree--loop interference
& out-of-equilibrium decays
& washout, $\Delta B\neq0$ searches\\
\midrule
Decay leptogenesis\newline (Section~\ref{sec:scalar_leptogenesis})
& parent or loop state
& $L$ violation; sphaleron conversion
& tree--loop interference, sneutrino mixing
& out-of-equilibrium decays
& neutrino data, LFV, collider searches\\
\midrule
Spontaneous baryogenesis\newline
(Section~\ref{subsec:spontaneous_baryogenesis})
& rolling background
& $B$- or $L$-violating interactions
& initial field configuration in some realizations
& not required; effective CPT breaking
& isocurvature, expansion history\\
\midrule
Affleck--Dine\newline (Section~\ref{subsec:affleck_dine})
& charged condensate
& explicit breaking of the global symmetry
& soft phases or initial phase
& nonequilibrium condensate evolution
& $Q$-balls, isocurvature\\
\midrule
Axiogenesis\newline (Section~\ref{subsec:axion_baryogenesis})
& rotating PQ field
& sphalerons; $L$ violation in lepto-axiogenesis
& initial rotation / PQ charge
& initial rotation; transfer in quasi-equilibrium
& axion abundance, thermal history\\
\midrule
ALP leptogenesis\newline (Section~\ref{subsec:scalar_leptogenesis_models})
& nonthermal source of heavy neutrinos
& $L$ violation; sphaleron conversion
& tree--loop interference in neutrino decays
& out-of-equilibrium neutrino decays
& ALP mass and couplings, cosmology\\
\bottomrule
\end{tabularx}
\end{adjustwidth}
\end{table}

\vspace{0.2cm}
\subsection{Future directions}
\label{subsec:future}

An important step forward is to test the scalar sector relevant for electroweak baryogenesis. Future facilities, including the HL-LHC, FCC-ee, CEPC, and FCC-hh, could
probe complementary aspects of extended Higgs sectors through direct searches
for additional scalars, precision Higgs measurements, and measurements of
Higgs self-couplings~\cite{Curtin:2014jma,Kotwal:2016tex,Contino:2016spe,
Fuks:2017zkg}. Related possibilities have also been explored in the context
of a future muon collider~\cite{Aboudonia:2024frg}. These measurements would not, however, be sufficient to confirm electroweak baryogenesis. The new sources of $CP$ violation must also be probed, most directly through electric dipole moment searches. Current limits on the electron EDM already exclude substantial regions of the $CP$-violating parameter space relevant for
electroweak baryogenesis~\cite{ACME:2018yjb,Roussy:2022cmp,Biekotter:2025fjx}. On the other hand, next-generation searches are designed to probe EDMs well below the present bounds~\cite{Wu:2022yqp}.

A related challenge is to establish a reliable connection between experimentally accessible parameters and the finite-temperature evolution of the scalar sector. Perturbative finite-temperature calculations have limitations, including the gauge dependence discussed in Section~\ref{subsec:EWBG_constraints}. Thermal effective field theory, higher-order calculations, and lattice simulations are therefore central to improving the theoretical reliability of such predictions~\cite{Kainulainen:2019kyp,Ramsey-Musolf:2019lsf,Ramsey-Musolf:2024ykk}. Future gravitational-wave observations, particularly with LISA, offer a complementary probe of the electroweak phase transition~\cite{Caprini:2019egz,Ramsey-Musolf:2024ykk,Ghosh:2025rbt}. Depending on the thermal history, collider and gravitational-wave searches can have substantially different sensitivities~\cite{Braathen:2025svl} although in some regions their sensitivities can overlap~\cite{Ramsey-Musolf:2024ykk}. Combining information from the two may therefore help us to distinguish models of the electroweak transition. If signals are observed in both channels, comparing them can test whether they originate from the same transition.

Testing decay-based baryogenesis and leptogenesis depends strongly on the model and the energy scale. If the scalar states responsible for generating the asymmetry lie at comparatively low scales, collider searches may probe them directly and can be complemented by low-energy searches for the baryon- or lepton-number-violating interactions~\cite{FileviezPerez:2022ypk,Chun:2017spz,Fridell:2021gag}. Neutron--antineutron oscillations provide a distinctive probe of $\Delta B=2$ dynamics. Future neutron--antineutron experiments~\cite{Addazi:2020nlz} may be able to test parameter regions compatible with baryogenesis or, in some cases, constrain them through the washout induced by the same interactions~\cite{Fridell:2021gag}. On the other hand, leptogenesis from out-of-equilibrium decays is generally beyond the direct experimental reach since parent scalars are typically too heavy to be produced at colliders. Yet, observing sufficiently strong $\Delta L=2$ processes, for example at colliders or in neutrinoless double-beta decay, could imply washout strong enough to exclude some high-scale leptogenesis scenarios~\cite{Chun:2017spz}. In this sense, progress will rely on combining direct searches for new scalars with searches for baryon- or lepton-number-violating processes~\cite{Barrow:2022gsu,Elor:2022hpa,FileviezPerez:2022ypk}.

Coherent scalar dynamics can also leave observable signatures. In spontaneous baryogenesis, cosmological observations can constrain the scalar dynamics through the post-baryogenesis expansion history and baryon isocurvature perturbations~\cite{DeSimone:2016ofp}. In scenarios with a light axion-like field, the dark-matter problem can also be addressed. Accounting for the baryon asymmetry and dark-matter abundance together further constrains the field's parameters, such as its mass, decay constant, and low-energy couplings. These constraints can identify parts of the parameter space accessible to laboratory searches, astrophysical observations, and dark-matter experiments~\cite{Co:2020xlh}. Furthermore, the coherent scalar motion can modify the early expansion history. For example, an axion-driven kination era associated with axiogenesis can leave characteristic signatures in the primordial gravitational-wave spectrum that could be probed by future observations~\cite{Co:2021lkc}. Among these, Affleck--Dine baryogenesis is more difficult to test directly because of the high scales involved. However, if the condensate fragments into sufficiently long-lived $Q$-balls, their subsequent domination and decay can enhance the primordial gravitational-wave spectrum, which can provide an observable probe~\cite{White:2021hwi}.





\acknowledgments{The author thanks Maxim Khlopov and Tatsu Takeuchi for the comments on the manuscript. The author interacted with ChatGPT and Claude for help in the literature search, as well as for occasional grammar and wording suggestions. All cited papers were read and examined by the author to the extent necessary for this survey. The author takes full responsibility for the content.}




\reftitle{References}
\bibliography{Baryo-review}
\end{document}